\documentclass[%
 reprint,
superscriptaddress,
nofootinbib,
nobibnotes,
 amsmath,amssymb,
 aps,
prl,
floatfix,
longbibliography
]{revtex4-1}

\usepackage{color}
\usepackage{array} 
\usepackage{amsmath}
\allowdisplaybreaks
\usepackage{float}
\usepackage{graphicx}
\usepackage{epstopdf}
\usepackage[labelfont=bf,labelsep=period,justification=raggedright,singlelinecheck=false,font=small]{caption}

\usepackage{wrapfig}
\usepackage{verbatim}
\usepackage{amssymb}
\usepackage[normalem]{ulem}

\usepackage[T1]{fontenc}
\usepackage[utf8]{inputenc}
\usepackage{comment}
\usepackage{multirow}
\usepackage{placeins} 
\usepackage{subfigure}
\usepackage{threeparttable}
\usepackage{booktabs}
\usepackage{orcidlink}
\usepackage{dcolumn}
\usepackage{bm}
\usepackage[mathlines]{lineno}
\usepackage{tabularx}
\usepackage[export]{adjustbox}
\usepackage{url}
\usepackage{academicons}
\usepackage{xcolor}
\usepackage{hyperref}

\newcommand\Jc[1]{{\color{cyan} \bf #1}} 

\newcommand{\msun}{{\rm M}_{\odot}}

\hypersetup{
    pdfnewwindow=true,    
    colorlinks=true,      
    linkcolor=blue,       
    citecolor=blue,       
    filecolor=blue,       
    urlcolor=blue         
}

\newcommand{\prlsecnew}[2][]{%
  \par\medskip\noindent
  \phantomsection
  \if\relax\detokenize{#1}\relax\else\label{#1}\fi
  \textit{#2---}%
}

\defcitealias{He251006}{He25}  
\defcitealias{Tajalli25StrongLensingSIDM}{Tajalli25}
\defcitealias{Diemer19concentration}{Diemer19}
\defcitealias{Ludlow16CM}{Ludlow16}
\defcitealias{Dekker24dwarfgalaxyBT}{Dekker25}
\defcitealias{Chabanier19LyalphaPS}{Chabanier19}

\begin{document}

\title{Explaining dense perturbers in strong lensing with a small-scale-enhanced primordial power spectrum}

\author{Jianhao Wu \orcidlink{0009-0000-7431-7885}}
\thanks{\scriptsize \!\! Contact Author}
\email{jianhao.wu@link.cuhk.edu.hk}
\email{jianhao.wu@wisc.edu}
\affiliation{
 Department of Physics, The Chinese University of Hong Kong, Shatin, Hong Kong, China
}
\affiliation{Department of Physics, University of Wisconsin–Madison, Madison, Wisconsin, USA
}
\author{Tsang Keung Chan \orcidlink{0000-0003-2544-054X}}
\thanks{\scriptsize \!\! Contact Author}
\email{tsangkeungchan@cuhk.edu.hk}
\affiliation{
 Department of Physics, The Chinese University of Hong Kong, Shatin, Hong Kong, China
}

\author{Samuel Lange \orcidlink{0009-0007-0679-818X}}
 \email{samuel.c.lange@cuhk.edu.hk}
\affiliation{
 Department of Physics, The Chinese University of Hong Kong, Shatin, Hong Kong, China
}

\author{Haina Huang\orcidlink{0009-0004-4765-0358}}
\affiliation{
 Department of Physics, The Chinese University of Hong Kong, Shatin, Hong Kong, China
}

\date{\today}

\begin{abstract}

Perturbers in the strong lensing systems J0946+1006 and B1938+666 exhibit anomalously high concentrations, challenging standard cosmology. We validate the Diemer19 semi-analytic concentration--mass model against our blue-tilted simulations and show that a blue-tilted primordial power spectrum simultaneously reproduces the concentrations of both naturally within $1\sigma$. We also infer strong-lensing lower bounds on $(k_p,m_s)$ that, with upper limits from Milky Way dwarfs and the Lyman-$\alpha$ forest, confine the parameter space to a band with $m_s$ increasing with $k_p$, starting at $ (1.5\,h$ $\mathrm{cMpc}^{-1},1.4)$.

\end{abstract}

\maketitle

\prlsecnew[sec:Introduction]{Introduction} 
The standard cosmological model has achieved enormous success during the past several decades and consists of two parts: firstly, a single-field slow-roll inflation model \citep{Guth81inflation,Lidd93inflation,Stei84inflation,Salopek1990inflation,Lidd1992inflation} generating a nearly power-law (PL) form primordial matter power spectrum (PPS) \cite{Lyth99inflation}; and secondly, the $\Lambda$CDM  (Dark Energy + Cold Dark Matter) cosmological model \citep{Peeb93cosmology,Fren1985LCDMsim}. Whilst this model is well supported at large scales \citep{Planck18result}, there are still some observational challenges at small scales (< Mpc) \citep{Mao98LensingSubstructure,Dalal02fluxratioanamoly,Vegetti101006,Vegetti12B1938+666,Labbe23highzgalaxiesreport,Kim18NoMSP,Mull24M83}.

One challenge to the standard cosmology is over-concentrated halo perturbers discovered in strong lensing  \citep[e.g.][]{Vegetti23StrongLensingReview}. Up to now, three low-mass perturbers have been detected with high confidence using gravitational imaging in galaxy-scale strong lenses: perturbers A and V in JVAS B1938+666 \citep{Vegetti12B1938+666,Tajalli25StrongLensingSIDM, Powell25Vhalo}; perturber H in SDSS J0946+1006 \citep{Vegetti101006, Minor211006}. Perturber V in the lensing system JVAS B1938+666 was only recently discovered by \citep{Powell25Vhalo}, and has a reported mass of order $\sim 10^{6} \msun$ with the mass profile reported as a composite of unresolved point mass and a constant surface density profile \cite{Vegetti26NA}. The mechanism to produce such a profile is still in active debate, e.g., the co-evolution of an SIDM-seeded black hole with its surrounding dark-matter halo \cite{Zeng26SIDM_PerturberV_SIDM}, or a nuclear star cluster, so in this paper we focus only on the well-studied perturbers A and H.

Both detected substructures A and H have much higher concentrations than expected from the current concentration-mass-redshift relationship based on the standard cosmology model, with model concentrations ranging from $3$--$15\sigma$ above the predicted value \citep{Tajalli25StrongLensingSIDM, Enzi251006, Minor211006, He251006}. The Self-Interacting Dark Matter model (SIDM) has been used to attempt to resolve this tension \citep{Nadler23SIDMStrongLensing,Enzi251006, Tajalli25StrongLensingSIDM} since SIDM halos could become highly centrally concentrated via gravothermal core collapse (depending on the interaction strength parameter and the system’s evolutionary stage \citep{Tulin18SIDM, Zeng22SIDM, Yang22SIDM, Yang25SIDM}), thereby explaining the high concentration of perturbers A and H \citep{Tajalli25StrongLensingSIDM, Shubo251006,Enzi251006,He251006}.

In this letter, we propose an alternative explanation for these over-concentrated perturbers by using a `blue-tilted' (BT) model which enhances the primordial power spectrum at the small scale (< 1Mpc). Analytic models and simulations in \citep{Bringmann2012ultracompactminihalo,Hira15bluetilt,Inman23EnhancedSmallScaledarkage,
Esteban24lumpy,Dekker24dwarfgalaxyBT,Wu25BTZoomIn} have shown that since the BT model leads to early dark matter halo formation, dark matter halos tend to be more concentrated due to the higher over-density of the Universe when the cores of these dark matter halos were formed. \cite{Wu25BTZoomIn} has also shown that, for subhalos with the same maximum circular velocity $V_{\rm max}$, BT subhalos would reach $V_{\rm max}$ at a smaller radius $R_{\rm max}$, indicating a higher concentration. This could explain the modelled concentration values without invoking a new dark matter model.

A BT-PPS could be produced by various non-standard early universe scenarios: the running mass model of slow roll
inflation \citep{Kohri2008PBHBT}; warm inflation, which permits the inflaton to couple with other fields and dissipate energy \citep{Arya20WarmInflation};  axion models that feature a hyperbolic field-space geometry \cite{Sai26BlueTilt}; finally, some multi-field hybrid inflation models, which predict naturally a broken power-law, blue tilted primordial power spectrum \citep{Linde94Hybridinflation, Wang24BTinflationtheory, Wang25HybridInflation}. 


BT also has close connections with primordial black hole (PBH) theories. On the one hand, BT has been explored as a phenomenological explanation for PBH production: \citep{Sureda21PBHBT} shows the broken power-law form BT can produce an extended PBH mass distribution, using the Press–Schechter formalism. On the other hand, the discrete nature of PBH can also add an isocurvature term, which enhances the small-scale matter power spectrum, both for the monochromatic mass functions \citep{Inman2019PBHBT, Liu22PBHJWST, 2025LiuPBHBookChapter} and for the extended mass functions \citep{Padilla21PBHBT}.


The BT model is also motivated by the recent astrophysical observations. Recently, the James Webb Space Telescope (JWST) discovered an unexpected abundance of luminous galaxies at high redshift \cite{Labbe23highzgalaxiesreport}\footnote{However, the massive high-redshift galaxy candidates reported by \cite{Labbe23highzgalaxiesreport} remain under debate (see \cite{Prada2026SFE,Somerville26galaxyformation}).} (more recently \cite{Harikane2024JWST,PerezGonzalez2025JWST}), which has implied that massive galaxies form much earlier than expected in the standard cosmology. The BT model could help alleviate this tension by accelerating structure formation at high redshift \citep{Para23bluetiltjwst,Hira24bluetilt,2026arXiv260522161K}.

This letter consists of two analyses: firstly use cosmological simulations to validate that the \citetalias{Diemer19concentration} \citep{Diemer19concentration} concentration-mass-redshift semi-analytical model, which has been used in standard Cold or Warm dark matter models, can successfully be applied to a different, blue-tilted primordial power spectrum. We then combine the strong-lensing observations of the two over-concentrated halos (perturber A in B1938+666, perturber H in J0946+1006) with existing constraints from the central densities of Milky Way dwarf galaxies \citep{Dekker24dwarfgalaxyBT} and the Lyman-$\alpha$ forest \citep{Chabanier19LyalphaPS,Abolfathi18DR14} to constrain the parameter space of the BT model. Secondly, we select two BT models within the jointly allowed parameter region and assess how well they reproduce the observed concentration--mass (c--M) and log-slope--projected-mass ($\gamma_{2D}-M_{2D}$) relations.

\prlsecnew[sec:Data]{Perturber Data} Perturber A in the lensing system JVAS B1938+666 ($z_{\rm lens}=0.881$) was first discovered by \citep{Vegetti12B1938+666} with halo mass $M_{200c}\sim 10^{8} \msun$ (where the subscript "$200c$" indicates the enclosed mass within a sphere where the mean mass density of that sphere is 200 times the critical density of the universe). Follow-up studies have shown its concentration is unusually high, approximately $4\sigma$ away \citep{Despali251006and666, Tajalli25StrongLensingSIDM}from the standard mass-concentration relation \citep{Ludlow16CM} in PL+$\Lambda$CDM. In this paper, we use the recent model from \citetalias{Tajalli25StrongLensingSIDM}  \citep{Tajalli25StrongLensingSIDM} for perturber A in our analysis. Whilst \citetalias{Tajalli25StrongLensingSIDM} explored multiple halo density profile models, we adopt their `NFW (free $c_{\rm vir}$)' model (with free redshift) throughout, which has competitive Bayes factors compared to their other models and is the same model considered by \citetalias{He251006}.

Perturber H in the lensing system SDSS J0946+1006 ($z_{\rm lens}=0.222$) was first discovered by \citep{Vegetti101006} with  mass $M_{200c} \sim 10^{9} \msun$. It was subsequently confirmed to exhibit an unexpectedly high concentration compared to predictions from numerical simulations based on standard PL+$\Lambda$CDM \citep{Minor211006,Enzi251006,Tajalli25StrongLensingSIDM, He251006}, with a $3$––$15\sigma$ tension to the expected mass-concentration relationship. While these studies (as well as \citetalias{Tajalli25StrongLensingSIDM}) assumed the perturber to be entirely dark, \citetalias{He251006} \citep{He251006} proposed an alternative scenario by incorporating light from the perturber in the lens modeling\footnote{Note that whilst \citetalias{He251006} include perturber light, they do not include an explicit baryonic component of perturber mass, fitting only an NFW mass profile.}, which leads to a relatively lower inferred concentration and thus alleviates some of this tension. However, even in the \citetalias{He251006} luminous model, the concentration remains at $\sim 2\sigma$ higher than predicted. We include the \citetalias{Tajalli25StrongLensingSIDM} (dark model) and \citetalias{He251006} (dark \& luminous models) in the analysis of this paper, and we adopt the \citetalias{He251006} luminous model as our default benchmark for perturber H in the likelihood calculations.

Table \ref{tab:observations} summarizes the adopted properties of both perturbers A and H. Perturber A is commonly interpreted as a line-of-sight field halo \citep{Vegetti12B1938+666} while perturber H is thought to be a subhalo at the same redshift as the main deflector. For consistency across both systems, we express all masses and concentrations in the $200c$ critical-overdensity convention ($M_{\rm 200c}$, $c_{\rm 200c}$), evaluated at their respective adopted redshifts. For observations reporting other definitions, such as $M_{\rm vir}$ and $c_{\rm vir}$ in \citetalias{Tajalli25StrongLensingSIDM}, we convert these values to $M_{\rm 200c}$ and $c_{\rm 200c}$ using \texttt{COLOSSUS} \citep{Diemer18Colossus}\footnote{See \texttt{changeMassDefinition} function at \url{https://bdiemer.bitbucket.io/colossus/}}. Uncertainties are propagated by varying $M_\mathrm{vir}$ and $c_\mathrm{vir}$ independently at their $1\sigma$ boundaries, assuming no covariance between the two. These values are reported in Table \ref{tab:observations}, along with $M_{2D}$ (the 2D projected enclosed dark matter mass within the robust radius\footnote{In strong lensing studies, robust radius is the radius at which the relative error on the deflection angle (and hence also on the projected mass) is minimised.}) and $\gamma_{2D}$ (the slope of 2D projected dark matter density profile in the log space at the robust radius).


\begin{table*}
\centering
\caption{%
    Parameters for the perturbers A and H used in this work.
    $z_\mathrm{lens}$ and $z_\mathrm{pert}$ denote the redshifts of the main lens
    and the perturber, respectively.
    Tajalli+25 originally quoted $M_\mathrm{vir}$ and $c_\mathrm{vir}$,
    which have been converted using \textsc{colossus}
    \citep{Diemer18Colossus} at the measurement redshift.
    All masses and concentrations are in $\log_{10}$ space;
    errors are $1\sigma$.
    $M_{2\mathrm{D}}$ and $\gamma_{2\mathrm{D}}$ are the projected mass and
    logarithmic density slope evaluated at $r_\mathrm{robust}$ (shown in the table).
    $^\dagger$ indicates the default benchmark model for each perturber used in the likelihood analysis.
}
\label{tab:observations}
\begin{tabular}{lclccccccc}
\toprule
Perturber & $z_\mathrm{lens}$ & Reference & Model & $z_\mathrm{pert}$ & $\log_{10}(M_{200\mathrm{c}}/\mathrm{M}_\odot)$ & $\log_{10}(c_{200\mathrm{c}})$ & $r_\mathrm{robust}$ (kpc) & $\log_{10}(M_{2\mathrm{D}}(<r_\mathrm{robust})/\mathrm{M}_\odot)$ & $\gamma_{2\mathrm{D}}(r_\mathrm{robust})$ \\
\midrule
    B1938+666 A & $0.881$ & \citetalias{Tajalli25StrongLensingSIDM}$^{\dagger}$ & dark & $0.123$ & $8.68^{+0.25}_{-0.25}$ & $2.17^{+0.21}_{-0.19}$ & $0.091$ & $7.48^{+0.16}_{-0.37}$ & $-0.85^{+0.18}_{-0.14}$ \\
    J0946+1006 H & $0.222$ & \citetalias{Tajalli25StrongLensingSIDM} & dark & $0.243$ & $10.23^{+0.08}_{-0.09}$ & $2.31^{+0.12}_{-0.10}$ & $0.701$ & $9.53^{+0.05}_{-0.05}$ & $-1.26^{+0.09}_{-0.09}$ \\
     &  & \citetalias{He251006} & dark & $0.222$ & $9.80^{+0.30}_{-0.21}$ & $2.50^{+0.37}_{-0.31}$ & $1.000$ & $9.74^{+0.40}_{-0.15}$ & $-1.84^{+0.10}_{-0.19}$ \\
     &  & \citetalias{He251006}$^{\dagger}$ & luminous & $0.222$ & $9.50^{+0.28}_{-0.26}$ & $1.70^{+0.48}_{-0.53}$ & $1.000$ & $9.09^{+0.36}_{-0.34}$ & $-1.43^{+0.50}_{-0.35}$ \\
\bottomrule
\end{tabular}
\end{table*}

\prlsecnew[sec:Methodology]{Methodology} We adopt a broken power-law form of the BT formalism for the primordial power spectrum $P_i(k)$ as in \cite{Hira15bluetilt, Hira24bluetilt,Wu25BTZoomIn}:
\begin{align}
     P_i(k) \propto \left\{\begin{matrix}
 k^{n_s}, &  ({\rm for}\; k\leq k_p), \\
 k^{n_s} \cdot {(\frac{k}{k_p})}^{m_s-n_s}, & ({\rm for}\; k > k_p), \\
\end{matrix}\right.  
\end{align}
which deviates only on small scales ($k > k_p$) from the traditional single-PL model:
\begin{align}
    P_i(k) \propto k^{n_s},
    \label{eq:Pk_PL}
\end{align}
where $n_s$ is the large scale ($k < k_p$)  spectral index.

As shown above, BT has two additional parameters: pivot scale $k_p$ and small-scale spectral index $m_s$. $k_p$ controls where the power spectrum is enhanced ($k>k_p$), whereas $m_s$ ($ > n_s$ for BT, $ < n_s$ for a red-tilt) determines how strong the enhancement is.

To calculate the halo concentration and density profiles from the primordial power spectrum, we adopt the semi-analytical concentration model of \citetalias{Diemer19concentration} \citep{Diemer19concentration}, implemented in the public code \texttt{COLOSSUS} \citep{Diemer18Colossus} and validated in \hyperref[sec:Sim]{\textit{Simulations}} and \hyperref[subsec:DiemerValidation]{\textit{End Matter}}. This model relates halo concentration to the peak height and the effective local slope of the linear matter power spectrum, making it a natural framework for studying departures from the standard power-law primordial spectrum, including small scale enhancements \citep{Esteban24lumpy}. Compared with models based primarily on halo assembly or collapse histories, \citetalias{Diemer19concentration} provides a more direct connection between modifications of the input power spectrum and the predicted concentration--mass--redshift relation. 


With the \citetalias{Diemer19concentration} model, we are able to study the ability of BT to explain perturbers A and H in \hyperref[sec:result]{\textit{Results}}. For halos with masses between $10^7 - 10^{13} \msun$, we adopt the \citetalias{Diemer19concentration} model to compute the concentration-mass relation (c--M relation). We assume a log-normal scatter of $\sigma_{\log_{10}c} \simeq 0.23$, which is consistent across the three power-spectrum models measured from our cosmological simulations (PL, BT [$k_p=1\,h/{\rm cMpc};\ m_s=1.5$], BT [$k_p=5\,h/{\rm cMpc};\ m_s=1.5$]; see \autoref{tab:cm_scatter} in \hyperref[subsec:DiemerValidation]{\textit{End Matter}}). With this c--M relation, we compute $c_{200c}(M_{200c})$ and construct the corresponding density profile using the Navarro--Frenk--White (NFW) formalism \citep{NFW}, from which we extract $M_{2D}$ and $\gamma_{2D}$ (evaluated at the robust radius) to compare with observational data.

We are thus able to calculate the likelihood of a certain BT parameter space dependant on these lensing parameters. We adopt $M_{2D}$ and $\gamma_{2D}$ rather than $M_{200c}$ and $c_{200c}$ as the input parameters for this likelihood as these are more robust observables for lensing perturbers \citep{Minor211006}, since the latter may have stronger degeneracies in terms of observation. We use
\begin{multline}
\ln \mathcal{L}(k_p, m_s)
=
\sum_{o \in \mathrm{obs}}
\ln \Biggl[
\iint
\mathcal{P}(\log_{10} M_{\mathrm{2D}}, \gamma_{\mathrm{2D}} \mid k_p, m_s)
\\
\times
\exp\Biggl(
-\frac{(\log_{10} M_{\mathrm{2D}}-\log_{10} M_{\mathrm{2D},o})^2}
{2\sigma_{\log_{10} M_{\mathrm{2D}},o}^2(\log_{10} M_{\mathrm{2D}})}
\\
-\frac{(\gamma_{\mathrm{2D}}-\gamma_{\mathrm{2D},o})^2}
{2\sigma_{\gamma_{\mathrm{2D}},o}^2(\gamma_{\mathrm{2D}})}
\Biggr)
\, d\log_{10} M_{\mathrm{2D}}\, d\gamma_{\mathrm{2D}}
\Biggr] .
\label{eq:likelihood}
\end{multline}

For fixed $(k_p,m_s)$, the pair $(\log_{10} M_{200\mathrm{c}}, \log_{10}c_{200\mathrm{c}})$ determines a unique NFW profile, from which a unique $(\log_{10} M_{\mathrm{2D}}, \gamma_{\mathrm{2D}})$ pair can be obtained numerically.
Therefore, the conditional probability distribution
$\mathcal{P}(\log_{10} M_{\mathrm{2D}}, \gamma_{\mathrm{2D}} \mid k_p, m_s)$
is obtained by mapping the joint conditional distribution
\begin{multline}
P(\log_{10}M_{200\mathrm{c}}, \log_{10}c_{200\mathrm{c}} \mid k_p, m_s)
=\\
P(\log_{10}c_{200\mathrm{c}} \mid \log_{10}M_{200\mathrm{c}}, k_p, m_s)
\\ \times
P(\log_{10}M_{200\mathrm{c}} \mid k_p, m_s).
\end{multline},
where for $P(\log_{10}c_{200\mathrm{c}} \mid \log_{10}M_{200\mathrm{c}}, k_p, m_s)$ we use the \citetalias{Diemer19concentration} c--M relation \citep{Diemer19concentration} to get the median $\log_{10}c_{\rm 200c}$ for each ($\log_{10}M_{\rm 200c}, k_p, m_s$). For the latter term $P(\log_{10}M_{200\mathrm{c}} \mid k_p, m_s)$, we assume the halo mass distribution follows the Bocquet+16 halo mass function \citep{Bocquet2016HMF} under the corresponding BT($k_p, m_s$); our upcoming work (Huang, Chan, \& Wu, in prep.) will demonstrate that Bocquet+16 fits the field-halo statistics of cosmological simulations well under the blue-tilted model. The integral (\autoref{eq:likelihood}) is evaluated by Monte Carlo sampling: for each $(k_p,m_s)$, we draw $N=50{,}000$ samples of $(\log_{10}M_{200\mathrm{c}},\log_{10}c_{200\mathrm{c}})$ from the joint conditional distribution above, map each sample to $(\log_{10} M_{\mathrm{2D}},\gamma_{\mathrm{2D}})$ numerically, and average the Gaussian kernel values over the samples. To be conservative, each asymmetric error bar is replaced by the larger of its two sides before evaluating the kernel, i.e.\ $\sigma = \max(\sigma_-, \sigma_+)$. The integral is performed jointly for perturber A in B1938+666 (\citetalias{Tajalli25StrongLensingSIDM} NFW free-$C_{\rm vir}$ result \citep{Tajalli25StrongLensingSIDM}) and perturber H in J0946+1006 (\citetalias{He251006} luminous result \citep{He251006}).


\prlsecnew[sec:Sim]{Simulations} To validate that the \citetalias{Diemer19concentration} model can be applied to a BT PPS, we use two independent simulation datasets: the larger-volume BT simulations of \citet{Wu25BTZoomIn}, which validate the statistical c--M relation; and two new small-box high-resolution simulations presented in this work, which validate the density profiles of individual halos.

For the former, we extract the c--M relationship for field halos in the mass range $10^7 - 10^{10}\ {\rm M\odot}$ from our BT simulations in \citep{Wu25BTZoomIn}, which span a larger cosmological volume and halo mass range than the small-box simulations described below. In \autoref{fig:c-m_m12i_highest} (\hyperref[subsec:DiemerValidation]{\textit{End Matter}}) we show that the \citetalias{Diemer19concentration} theoretical prediction is a good match to these simulations, and performs better than the \citetalias{Ludlow16CM} model.

\begin{figure}
\centering
\includegraphics[width=\columnwidth]{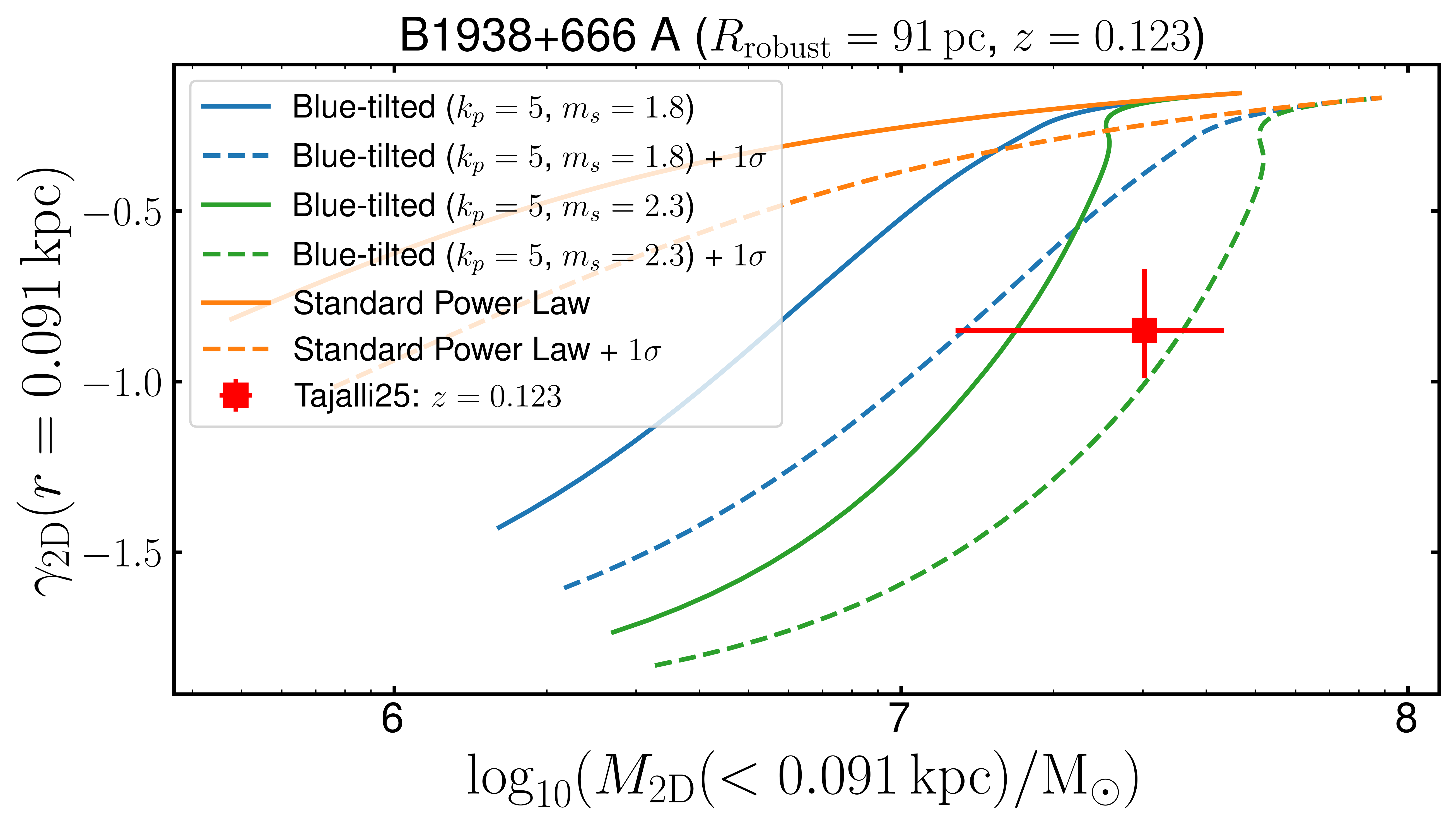}
\includegraphics[width=\columnwidth]{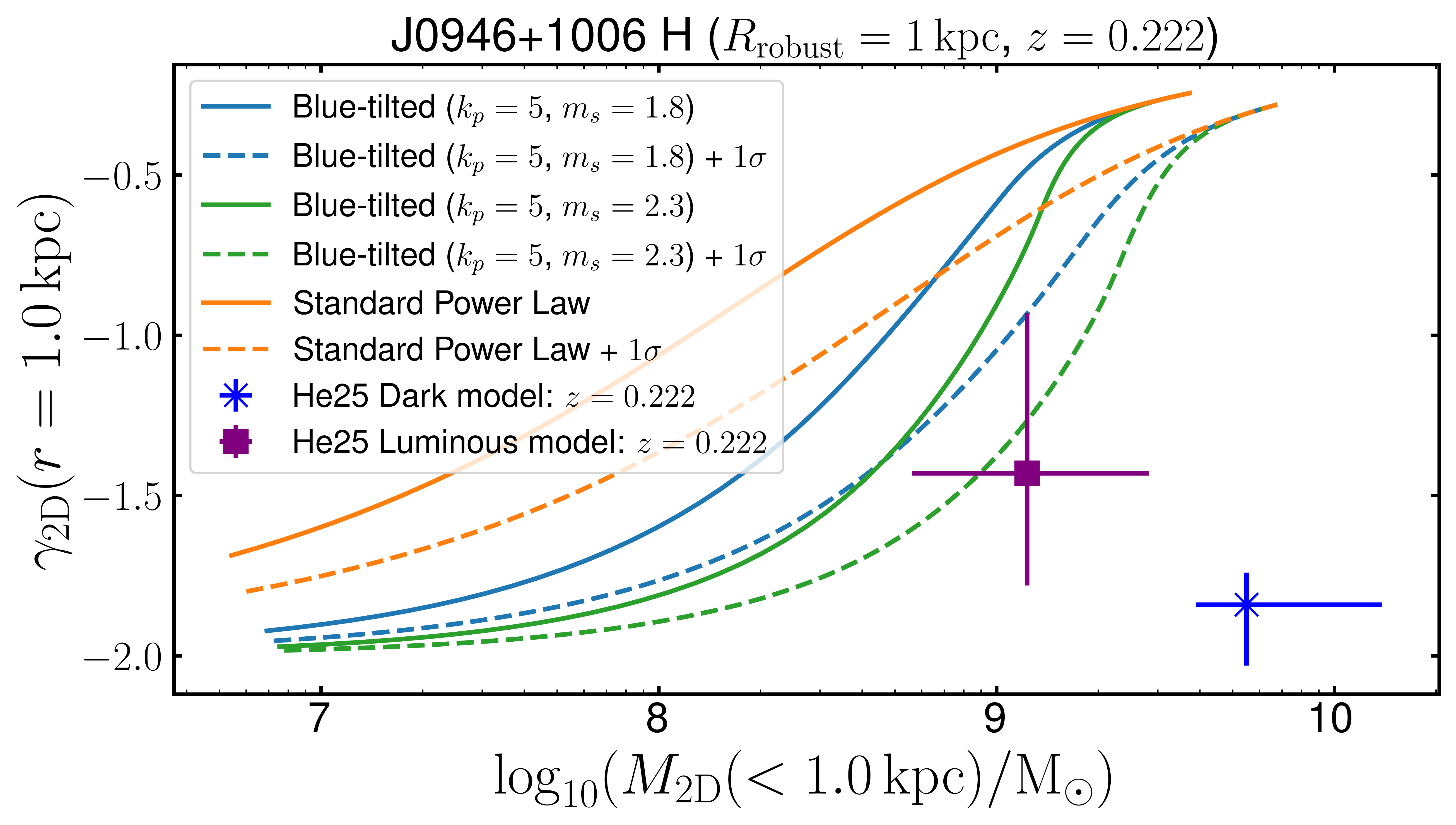}
\caption{The $\gamma_{2D}$--$\log_{10} M_{2D}$ relationship at the robust radius, predicted by \citetalias{Diemer19concentration} for PL PPS (orange) and BT PPS with $k_p=5\,h/{\rm cMpc}$, $m_s=1.8$ (blue) and $m_s=2.3$ (green). Solid lines show the median relation, while dashed lines indicate the $+1\sigma$ limit assuming a lognormal scatter of $\sigma = 0.23\,\rm{dex}$ in the underlying c--M relationship. \textit{Top panel:} Perturber A in B1938+666 at $z=0.123$, evaluated at the robust radius of 91~pc; the red symbol and its $1\sigma$ error bar are taken from \citetalias{Tajalli25StrongLensingSIDM}. \textit{Bottom panel:} Perturber H in J0946+1006 at $z=0.222$, evaluated at the robust radius of 1~kpc; the blue and purple symbols correspond to the dark and luminous perturber models from \citetalias{He251006}, respectively. All error bars represent $1\sigma$ uncertainties. The corresponding c--M relations for both perturbers are shown in \autoref{fig:cm_AH} in the \hyperref[subsec:cmAH]{\textit{End Matter}}.}
\label{fig:mgamma_AH}
\end{figure}

For the latter, we use the state-of-the-art cosmological simulation code \texttt{SWIFT} \citep{ascl18SWIFT,Scha23SWIFT}\footnote{\url{https://swiftsim.com/}} to carry out two N-body simulations of a small cosmic cubic volume with a side length of $0.5 \ {\rm cMpc}$ and a particle mass of $35 \ \msun$. Both use $k_p=5 \ h/{\rm cMpc}$, with $m_s=1.8$ and $m_s=2.3$, respectively, as representative BT models\footnote{These parameter choices are the two representative models shown in \autoref{fig:mgamma_AH}, allowing us to validate the \citetalias{Diemer19concentration} model directly at the parameter points used in our perturber analysis.}; the modified BT PPS is included through the initial condition generator \texttt{MUSIC} \citep{Hahn11}. For the cosmological parameters other than $k_p$ and $m_s$, we follow our previous work \citep{Wu25BTZoomIn}, which adopted the same parameters as the FIRE-2 simulations \citep{FIRE2, Wetz16m12i, Garr17m12f}. We use \texttt{HBT-HERONS} \citep{HanJiaxin17HBTplus,Victor25HBTHerons}\footnote{\url{https://github.com/SWIFTSIM/HBT-HERONS}} as the halo finder, and then use \texttt{SOAP}\footnote{\url{https://github.com/SWIFTSIM/SOAP}}\citep{McGibbon25SOAP} to calculate the spherical overdensity properties. We estimate the convergence radii using the two-body-relaxation criterion of \citet{power03DMSofteningLength}, following the implementation described in Equation 7 of \citet{Wu25BTZoomIn}.

\begin{figure}[t]
    \centering
    \includegraphics[scale=0.55]{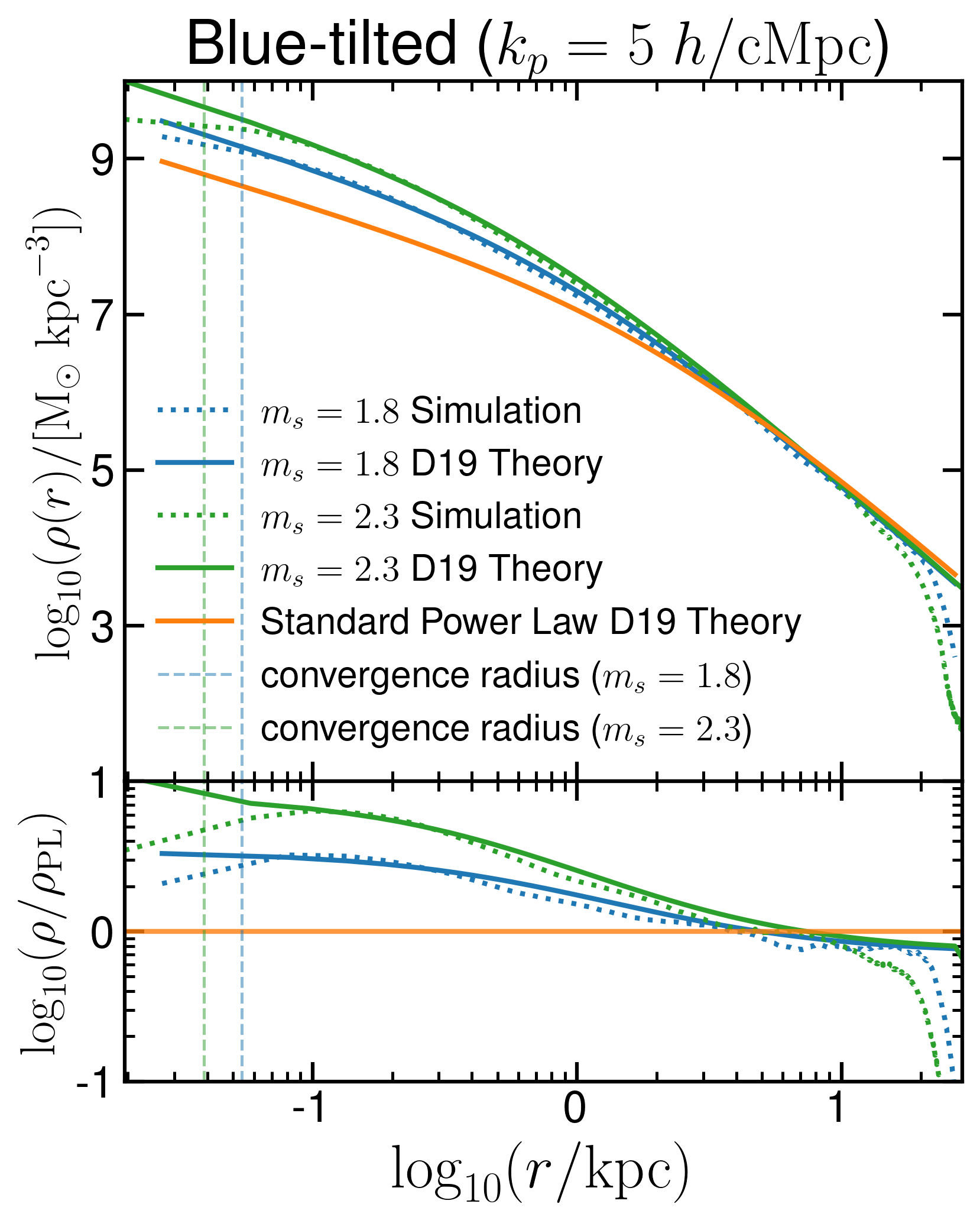}
    \caption{Radial density profiles of the largest halos at $z=0$ in our $k_p=5\,h/{\rm cMpc}$ small-box simulations: $m_s=1.8$ ($M_{\rm 200c}=10^{9.3}\,{\rm M\odot}$; blue) and $m_s=2.3$ ($M_{\rm 200c}=10^{9.4}\,{\rm M\odot}$; green).\protect\\
    The \textit{upper panel} shows the profiles measured from the simulations (dotted), the corresponding BT predictions from the \citetalias{Diemer19concentration} model (solid), and the analytical PL prediction evaluated at the mass of the $m_s=1.8$ halo (orange solid).\protect\\
    The \textit{lower panel} shows the logarithmic density relative to this analytical PL prediction for each simulation (dotted) and its BT prediction (solid); the orange horizontal line marks equality with PL.\protect\\
    The vertical dashed lines mark the Power convergence radii, inside which numerical two-body relaxation can affect the profiles \citep{power03DMSofteningLength,Wu25BTZoomIn}.
    }
    \label{fig:radial_density_profile}
\end{figure}

We show the radial density profiles of the most massive halos in the $m_s=1.8$ and $m_s=2.3$ small-box simulations, with $M_{\rm 200c}=10^{9.3}$ and $10^{9.4}\,{\rm M_\odot}$, respectively, in the upper panel of \autoref{fig:radial_density_profile}, along with the \citetalias{Diemer19concentration} predictions for BT and, for comparison, its analytical PL prediction evaluated at the mass of the $m_s=1.8$ halo. The simulated and predicted BT profiles closely track one another over the resolved radial range. The lower panel shows that both BT models enhance the central halo density relative to the analytical PL prediction, with an enhancement of a factor of a few at a radius of $\sim100\,{\rm pc}$. We additionally test the \citetalias{Ludlow16CM} \cite{Ludlow16CM} c--M model for both halos and find that \citetalias{Diemer19concentration} better predicts their central densities at the individual-halo level (see \autoref{fig:density_profile_diemer19_vs_ludlow16} in \hyperref[subsec:DiemerValidation]{\textit{End Matter}}).


\prlsecnew[sec:result]{Results} For the first analysis in this paper, we add constraints to the BT parameter space based on the strong lensing perturber parameters and compare to the upper limits already imposed from Milky Way dwarf galaxy central densities \citep{Dekker24dwarfgalaxyBT}\footnote{By comparing the observed $L_V$--$M(<r_{1/2})$ relation (i.e. the V-band luminosity versus enclosed mass within the half-light radius) of Milky Way dwarfs to theoretical model predictions, they constrain the central densities and hence halo concentrations of dwarf galaxies, which translates into an upper limit on $m_s$ at fixed $k_p$ in the BT model.} and the Lyman-$\alpha$ forest \citep{Chabanier19LyalphaPS,Abolfathi18DR14}.

\begin{figure}[H]
    \centering
    \includegraphics[scale=0.45]{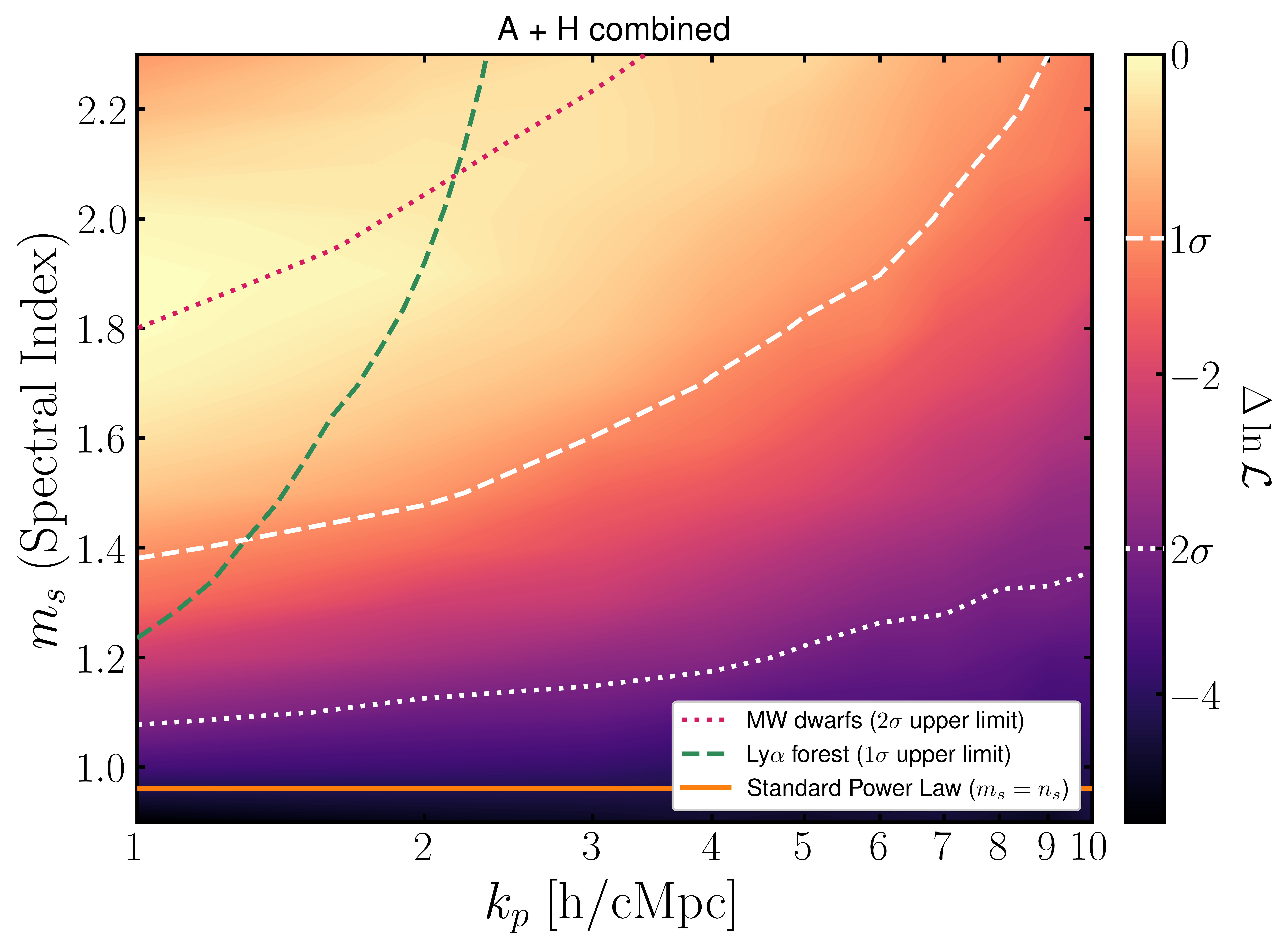}
    \caption{Parameter constraints for a blue-tilted PPS in the $(k_p, m_s)$ plane, based on observed strong lensing substructures (H in J0946+1006 and A in B1938+666). $k_p$ is the broken pivot scale beyond which BT can perform enhancement; $m_s$ is the blue tilt spectral index controlling the degree of enhancement at small scales. Colors indicate $\Delta \ln \mathcal{L}$ relative to the maximum. White contours mark the $1\sigma$ (dashed) and $2\sigma$ (dotted) lower confidence levels. The orange solid line marks the PL limit $m_s=n_s$. The magenta dotted line denotes the $2\sigma$ upper bound from Milky Way dwarf galaxy central densities \citep{Dekker24dwarfgalaxyBT}. The green dashed line shows the $1\sigma$ upper bound from the Lyman-$\alpha$ forest power spectrum \citep{Chabanier19LyalphaPS,Abolfathi18DR14}.}
    \label{fig:likelihood}
\end{figure}

We plot the resulting parameter space constraints in \autoref{fig:likelihood}. In this $(k_p, m_s)$ plane, the white lines represent our new lower bounds on the parameter space, derived from the difference between the log-likelihood of $(k_p, m_s)$ given the lensing constraints on perturbers A and H and its maximum value, $\Delta \ln \mathcal{L} \equiv \ln \mathcal{L}(k_p,m_s) - \ln \mathcal{L}_{\rm max}$, where $\ln \mathcal{L}(k_p,m_s)$ is given by Equation \ref{eq:likelihood} and shown as the colour shading. The orange solid line marks the PL limit $m_s=n_s$; the magenta dotted and green dashed lines show, respectively, the \citetalias{Dekker24dwarfgalaxyBT} ($2\sigma$) and \citetalias{Chabanier19LyalphaPS} ($1\sigma$) upper bounds on the BT parameter space. We see that the lensing-preferred region is an allowed band in which larger $k_p$ requires higher $m_s$; under all three constraints, the band begins around $k_p \approx 1.5\,h/\mathrm{cMpc}$, $m_s \approx 1.4$. 


For the second analysis, to illustrate the effect of BT on the substructure inference within this jointly-allowed range of BT parameter space, we select two representative models in \autoref{fig:mgamma_AH} below: $k_p=5$, $m_s=1.8$ (blue curves), which lies near the ${\sim}1\sigma$ edge of the combined strong-lensing likelihood at this pivot scale, and $k_p=5$, $m_s=2.3$ (green curves), a stronger BT case at the same $k_p$. 

Starting with B1938+666, \autoref{fig:mgamma_AH} (top panel) shows the $\gamma_{2D}-\log_{10} M_{2D}$ relationship predicted by \citetalias{Diemer19concentration} at $z=0.123$ (the redshift of perturber A given by \citep{Tajalli25StrongLensingSIDM}) for PL PPS and BT PPS, along with the observational data point with $1\sigma$ errors for the NFW (free-$c_\mathrm{vir}$) model from \citetalias{Tajalli25StrongLensingSIDM}. As the figure shows, the \citetalias{Diemer19concentration} BT PPS (with $k_p=5\,h/{\rm cMpc}$, $m_s=2.3$, green curves) can explain the \citetalias{Tajalli25StrongLensingSIDM} result within $1\sigma$ when considering a lognormal scatter of $\sigma = 0.23\,{\rm dex}$ in the c--M relationship. The $k_p=5$, $m_s=1.8$ BT model (blue curves) does not reach $1\sigma$ agreement for perturber A, yet still represents a substantial improvement over PL PPS. The PL PPS is known to be in strong tension with the data, with a deviation of $> 4\sigma$ from the c--M relationship in PL+$\Lambda$CDM \citep{Tajalli25StrongLensingSIDM,Duffy08LCDMConcentrationMassRelation}.

Turning to perturber H in J0946+1006, \autoref{fig:mgamma_AH} (bottom panel) shows the $\gamma_{2D}-\log_{10} M_{2D}$ relationship predicted by \citetalias{Diemer19concentration} at $z=0.222$ for PL PPS and BT PPS. The observational points in this figure are from \citetalias{He251006} at $z=0.222$. Taking as reference the robust measurements of $\gamma_{2D}-\log_{10} M_{2D}$, both the $k_p=5$, $m_s=1.8$ (blue) and $k_p=5$, $m_s=2.3$ (green) models explain the \citetalias{He251006} luminous model result within $1\sigma$. However, if the subhalo is assumed to be the dark model of \citetalias{He251006}, it remains an outlier with neither BT nor PL being able to explain the concentration within $1\sigma$. The corresponding c--M relation is shown in \autoref{fig:cm_AH} in the \hyperref[subsec:cmAH]{\textit{End Matter}}.

\prlsecnew[sec:DisAndConclu]{Discussion and Conclusion} We have demonstrated that the blue-tilted primordial power spectrum, which enhances small-scale structure formation, can provide a natural cosmological explanation for the seemingly anomalously high concentrations of low-mass perturbers in strong gravitational lensing. These dense lensing perturbers may therefore serve as a new observational probe of the primordial power spectrum at small scales ($k \gtrsim 1\,h/\mathrm{cMpc}$), a regime poorly constrained by current measurements including CMB \citep{Planck18result}, cosmic shear \citep{Troxel17DesCosmicShear} and SDSS luminous red galaxies (LRG) \citep{Blanton17SDSSsurvey}. Combining the strong-lensing likelihood on the BT parameter space with independent upper limits from the central densities of Milky Way dwarf galaxies \citep{Dekker24dwarfgalaxyBT} and the Lyman-$\alpha$ forest \citep{Chabanier19LyalphaPS,Abolfathi18DR14}, we identify and provide lower limits on an allowed $1\sigma$ band in $(k_p, m_s)$ consistent with current constraints, with $m_s$ increasing with $k_p$, beginning around $k_p \approx 1.5\,h/\mathrm{cMpc}$, $m_s \approx 1.4$ (\autoref{fig:likelihood}).

Self-Interacting Dark Matter (SIDM) is a popular alternative explanation for these dense perturbers, but it differs from the blue-tilted model in several crucial ways. First, SIDM can produce a wide range of density profiles from cored to cuspy, depending on the progress of gravothermal collapse (e.g. \cite{Tulin18SIDM,Zhong23SIDMbaryon}); in contrast, the blue-tilted model predicts a single mass-concentration relation (with scatter), given $m_s$ and $k_p$. Second, the BT model can produce \textit{more} substructures, as well as higher substructure concentrations \citep{Wu25BTZoomIn}, meaning the number density of MW substructures can be a signature to differentiate between SIDM and BT scenarios.


There are many ongoing and future strong lensing surveys from new observatories, e.g., the Euclid survey \citep{Euclid25quickQ1}, the Large Synoptic Survey Telescope (LSST) \citep{LSST}, and the Chinese Space Station Survey Telescope (CSST) \citep{CSST}. They are expected to discover tens of thousands of strongly-lensed systems \cite{Collett15forcast}, which would not only substantially sharpen our constraint on the primordial power spectrum, but also help to distinguish between SIDM and BT.

The final implication of our analysis concerns perturber H in J0946+1006: even within the BT framework, the luminous perturber model of \citet{He251006} is better accommodated than the dark model, which remains well beyond $1\sigma$ tension. This highlights the importance of accounting for light from the perturber when modeling massive perturbers in future lensing analyses. Future independent confirmation\footnote{A JWST GO program has been approved for Cycle 5 to deeply image this substructure under PID GO:12088, PI: Q.He.} of the galaxy counterpart of perturber H will be important to find whether this object is truely luminous, in which case the tension is resolved through BT, or whether it is truely dark, in which case it remains a strong outlier.

\prlsecnew[sec:Acknowledgments]{Acknowledgments} The research in this paper used the {\small SWIFT} open-source simulation code (http://www.swiftsim.com, \cite{ascl18SWIFT}) version 1.0.0, {\small MUSIC} \citep{Hahn11}, {\small HBT-HERONS} \citep{Victor25HBTHerons}, {\small SOAP} \citep{McGibbon25SOAP}, {\small VELOCIraptor}\citep{Elahi19VELOCIraptor} and {\small COLOSSUS} \citep{Diemer18Colossus}. This work also made use of matplotlib \citep{Hunt07matplotlib}, numpy \citep{vand11numpy}, scipy \citep{Jone01scipy,Virt20scipy} and NASA’s Astrophysics Data System. 


TKC is supported by the `Improvement on Competitiveness in Hiring New Faculties' Funding Scheme (4937210-4937211-4937212), the Direct Grant project (4053662,4443786,4053719) from the Chinese University of Hong Kong, and the RGC Early Career Scheme (24301524). SL and TKC are also supported by Research Committee: Strategic Seed Funding for Collaborative Research Scheme at the Chinese University of Hong Kong 2024.

We thank Lam Hui for helpful discussion, as well as Qiuhan He for the provision of detailed model parameters on J0946+1006. We thank Zhichao (Carton) Zeng for commenting our work and providing helpful suggestions. We acknowledge the support of the CUHK Central High-Performance Computing Cluster, on which the computation in this work has been performed; and we thank Edward So, Helen Chan, Anny Cheung, and Nicky Leung for their assistance.


\prlsecnew[sec:CodeData]{Code and Data Availability}
The analysis code used to produce the results and figures in this paper is available from Ref. \citep{wu_2026_22986002}, whereas
the raw simulation data are available from Ref. \citep{wu_2026_22986249} upon publication.

\bibliographystyle{apsrev4-1-JHEPfix}
\bibliography{main}

\clearpage

\appendix

\section{End Matter}

\subsection{Concentration--mass comparison for perturbers A and H}
\label{subsec:cmAH}

\begin{figure}[H]
\centering
\includegraphics[width=\columnwidth]{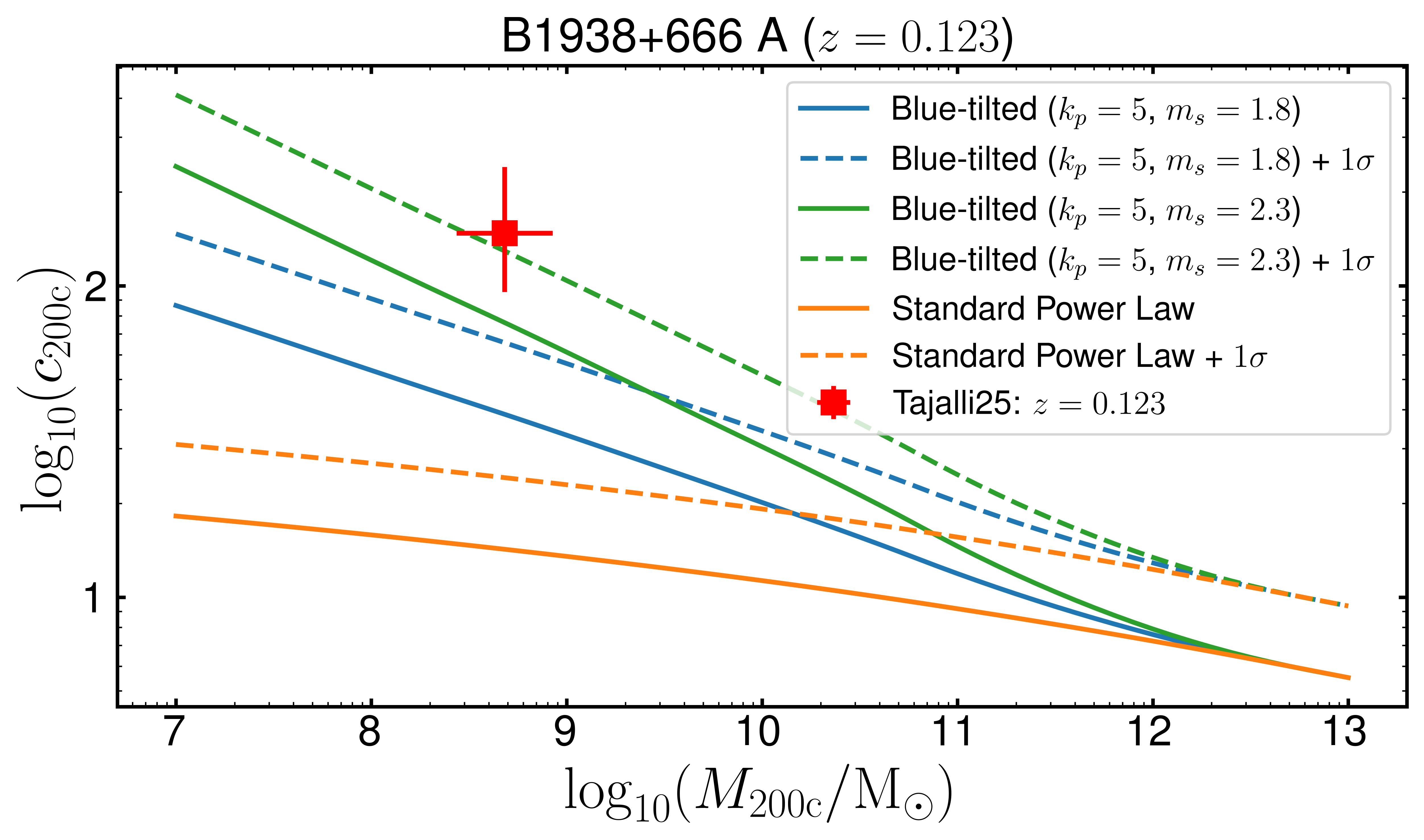}
\includegraphics[width=\columnwidth]{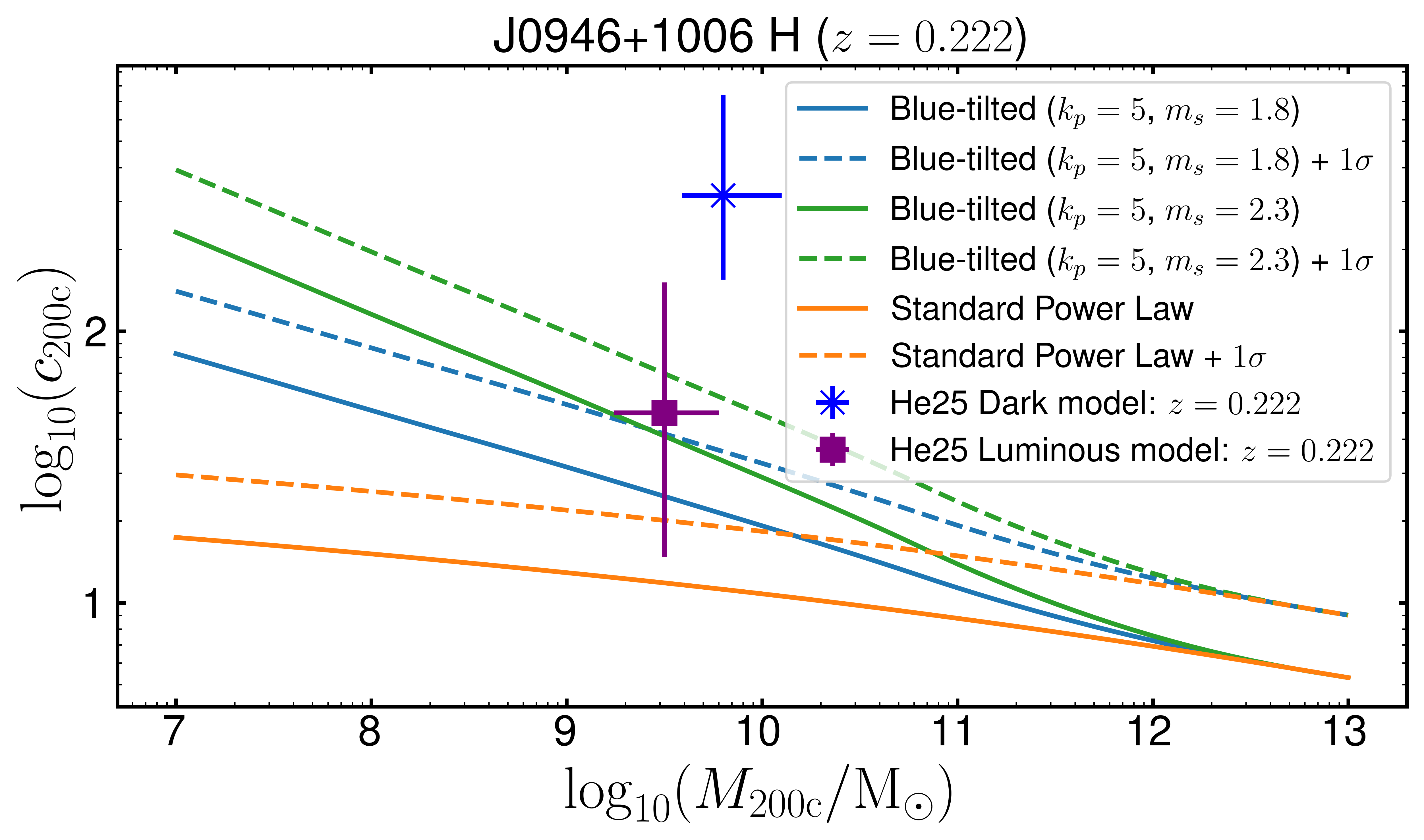}
\caption{The $\log_{10}$ concentration--mass ($c$--$M$) relation predicted by \citetalias{Diemer19concentration} for PL PPS (orange) and BT PPS with $k_p=5\,h/{\rm cMpc}$, $m_s=1.8$ (blue) and $m_s=2.3$ (green). Solid lines show the median relation, while dashed lines indicate the $+1\sigma$ limit assuming a lognormal scatter of $\sigma = 0.23\,\rm{dex}$. \textit{Top panel:} Perturber A in B1938+666 at $z=0.123$; the red symbol and its $1\sigma$ error bar are taken from \citetalias{Tajalli25StrongLensingSIDM}. \textit{Bottom panel:} Perturber H in J0946+1006 at $z=0.222$; the blue and purple symbols correspond to the dark and luminous perturber models from \citetalias{He251006}, respectively. All error bars represent $1\sigma$ uncertainties.}
\label{fig:cm_AH}
\end{figure}

For completeness, \autoref{fig:cm_AH} shows the concentration--mass ($c$--$M$) relation corresponding to the $M_{2D}$--$\gamma_{2D}$ analysis of perturbers A and H presented in the main text (\autoref{fig:mgamma_AH}). For perturber A, the BT ($k_p=5$, $m_s=2.3$) model explains the \citetalias{Tajalli25StrongLensingSIDM} point within $1\sigma$, the $m_s=1.8$ model falls just short, and PL remains in tension, consistent with \autoref{fig:mgamma_AH}. For perturber H, the \citetalias{He251006} luminous point is consistent with PL and both BT models within $1\sigma$, while the dark model remains an outlier under all three.

\subsection{Further validation of the "Diemer19" concentration-mass relation}
\label{subsec:DiemerValidation}

\begin{figure}[H]
    \centering
    \includegraphics[scale=0.55]{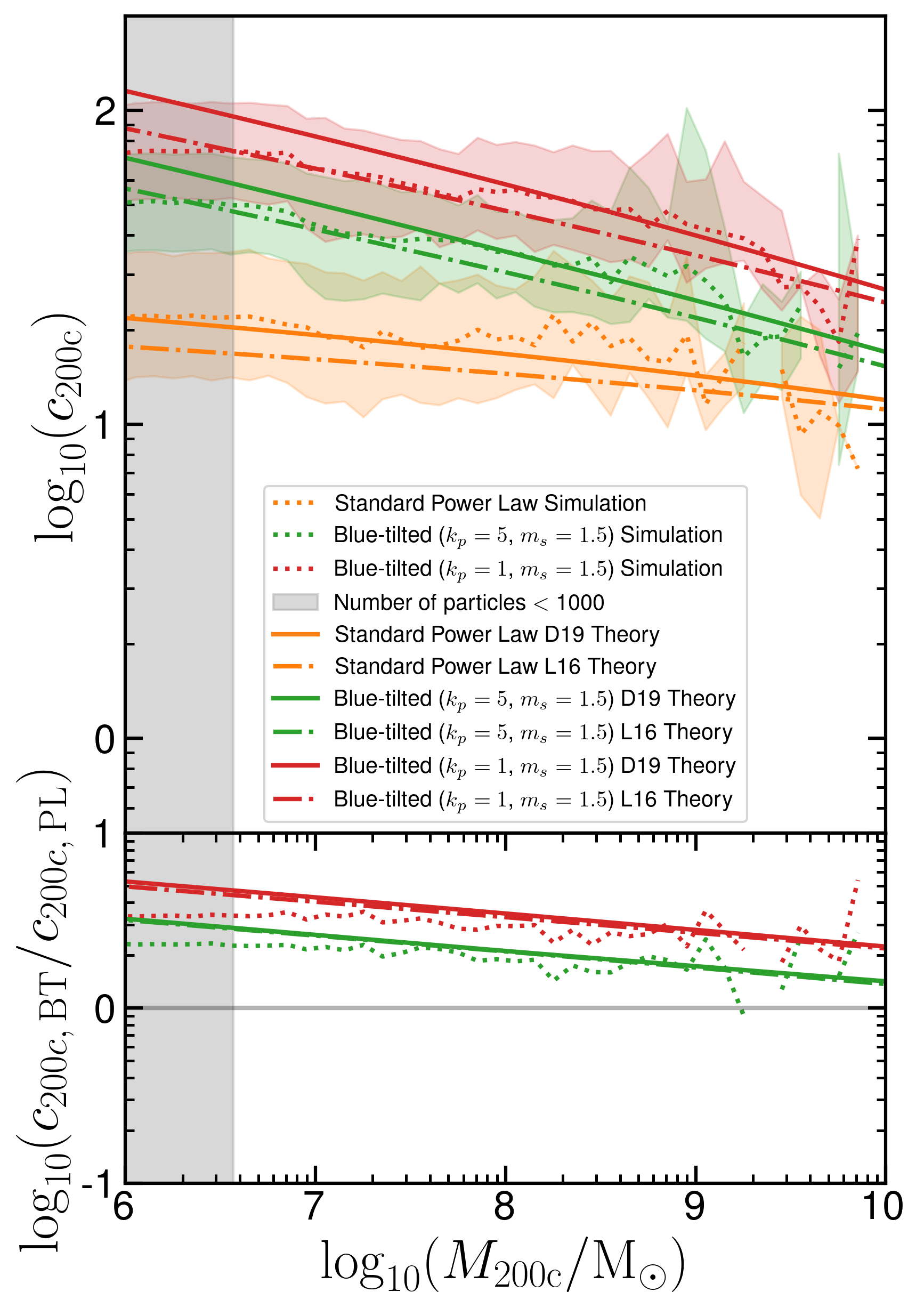}
    \caption{Statistical concentration--mass validation for field haloes in the high-resolution run of m12i in \cite{Wu25BTZoomIn} under the PL+$\Lambda$CDM, BT ($k_p=1$, $m_s=1.5$), and BT ($k_p=5$, $m_s=1.5$) models.\protect\\
    \textit{Upper panel}:$\log_{10}$ of $c_{200c}$ vs $M_{200c}$ for all field haloes situated beyond $R_{200c}$ from the main halo centre. Dotted lines show the simulation medians (binned by $\log_{10} M_{200c}$) with shaded 16th--84th percentile bands for PL (orange), BT $k_p=5$ (green), and BT $k_p=1$ (red). Solid lines are the theoretical predictions of the \citetalias{Diemer19concentration} model \cite{Diemer19concentration}; dash-dot lines show the \citetalias{Ludlow16CM} predictions \citep{Ludlow16CM}. \citetalias{Diemer19concentration} agrees better with the simulations for $M_{200c}\gtrsim10^{8}\,\msun$, the mass range relevant to the perturbers analysed in this work.\protect\\
    \textit{Lower panel}: $\log_{10}$ ratio of $c_{200c}^{\rm BT}$/$c_{200c}^{\rm PL}$ against $\log_{10} M_{200c}$ for the \citetalias{Diemer19concentration} theory (solid), the \citetalias{Ludlow16CM} theory (dash-dot), with the simulation medians (dotted).\protect\\
    In both panels, the \textit{shaded region} marks haloes with fewer than 1000 particles, where the inner structure is poorly resolved.
    }
    \label{fig:c-m_m12i_highest}
\end{figure}

As introduced in \hyperref[sec:Sim]{\textit{Simulations}}, we here provide further detail on the two simulation datasets used to validate the \citetalias{Diemer19concentration} model: the statistical c--M relation from the larger-volume simulations, and the individual-halo density-profile comparisons from the small-box simulations.

In our previous work \cite{Wu25BTZoomIn}, we performed cosmological simulations of the Milky Way host mass dark matter halo.
Although the two BT models considered there (the $k_p=1\,h/{\rm cMpc},\,m_s=1.5$ model and the $k_p=5\,h/{\rm cMpc},\,m_s=1.5$ model) differ in $(k_p, m_s)$ from the two small-box simulations used in this work ($k_p=5\,h/{\rm cMpc}$ with $m_s=1.8$ and $m_s=2.3$), the simulations in \cite{Wu25BTZoomIn} cover a larger volume and therefore contain a significantly larger number of halo samples. This enables a more robust statistical characterization of the concentration--mass (c--M) relation, which can be used as an independent validation of the \citetalias{Diemer19concentration} model \citep{Diemer19concentration}. To obtain the halo concentration $c_{\rm 200c}$, we utilized the \texttt{VELOCIraptor} halo finder \citep{Elahi19VELOCIraptor}. It implements the robust $V_{\rm max}$-based estimator proposed by \citep{Prada12CnfwDef}, evaluating the concentration for an overdensity threshold of 200 times the critical density.

The resulting c--M relations derived from the high-resolution run of m12i are shown in \autoref{fig:c-m_m12i_highest}. 
We find that \citetalias{Diemer19concentration} model fits better with the simulation median than the \citetalias{Ludlow16CM} model \citep{Ludlow16CM} in the mass range of the strong lensing perturbers studied here ($10^{8}-10^{10} \msun$), under both PL and BT.
\citetalias{Diemer19concentration}'s deviations from simulation become noticeable only in the low-mass regime (below $10^{8} \msun$), where halos are less well resolved.


We also quantify the log-normal scatter in concentration measured from the simulations.
\autoref{tab:cm_scatter} lists the per-model and combined median $\sigma_{\log_{10}c}$ (the quantity adopted in the likelihood calculation) and the equivalent $\sigma_{\ln c}$ (for comparison with the literature).
The scatter is remarkably stable across the three different models, supporting the use of a single combined value $\sigma_{\log_{10}c} = 0.23$ ($\sigma_{\ln c} \approx 0.53$) for all models.
This is higher than the previous result of $0.174$ under PL+$\Lambda$CDM cosmology given by Macciò+07 \citep{Macc07concentration_scattering}, who measured halos in the mass range $3\times10^{9}$--$3\times10^{13}\,h^{-1}\msun$. Our measurement covers $3\times10^{6}$--$10^{10}\,\msun$, which is both lower in mass and closer to the strong-lensing perturber mass scale. \citet{Diemer15Concentration} have shown that concentration scatter increases at lower halo masses in PL+$\Lambda$CDM cosmology, and (Huang, Chan, \& Wu, in prep.) find the same trend appears under BT+$\Lambda$CDM cosmology; the higher scatter we measure relative to Macciò+07 is therefore expected from the mass-range difference.

\begin{table}[H]
\centering
\caption{Log-normal concentration scatter measured from the high-resolution run of m12i.
For each power-spectrum model we compute $\sigma_{\log_{10}c} = \mathrm{std}(\log_{10}c_{200c})$
independently in each resolved mass bin and report the median across bins.
This per-bin estimator makes no assumption on the global shape of $c(M)$
and directly gives the conditional scatter used in the likelihood calculation.
The $\sigma_{\ln c}$ column ($= \ln 10 \times \sigma_{\log_{10}c}$) is provided for comparison with the literature.}
\label{tab:cm_scatter}
\begin{tabular}{llcc}
\toprule
Source & Model & $\sigma_{\log_{10}c}$ & $\sigma_{\ln c}$ \\
\midrule
This work & PL+$\Lambda$CDM                 & 0.23 & 0.53 \\
This work & BT+$\Lambda$CDM ($k_p=1$, $m_s=1.5$) & 0.25 & 0.57 \\
This work & BT+$\Lambda$CDM ($k_p=5$, $m_s=1.5$) & 0.22 & 0.52 \\
This work & Combined                                  & \textbf{0.23} & \textbf{0.53} \\
\bottomrule
\end{tabular}
\end{table}

\begin{figure}[H]
    \centering
    \includegraphics[scale=0.50]{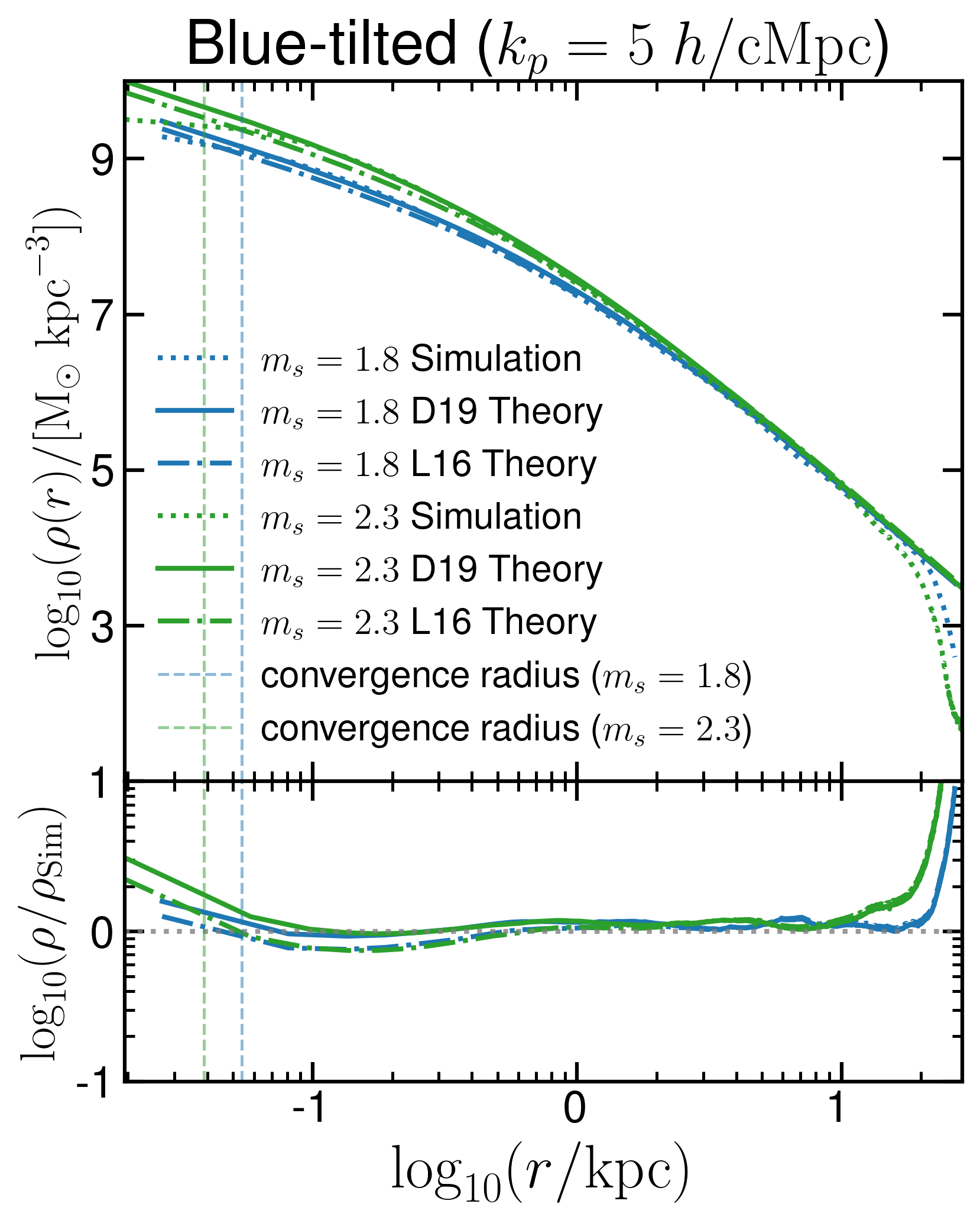}
    \caption{$\log_{10}-\log_{10}$ radial density profiles of the most massive halos in the $k_p=5\,h/{\rm cMpc}$ simulations: $m_s=1.8$ ($M_{\rm 200c}=10^{9.3}\,{\rm M\odot}$; blue) and $m_s=2.3$ ($M_{\rm 200c}=10^{9.4}\,{\rm M\odot}$; green), comparing the \citetalias{Diemer19concentration} and \citetalias{Ludlow16CM} c--M predictions.\protect\\
    \textit{Upper panel}: simulated density profiles (dotted), NFW profiles using the \citetalias{Diemer19concentration} concentrations (solid), and NFW profiles using the \citetalias{Ludlow16CM} concentrations (dash-dot). The \citetalias{Diemer19concentration} predictions more closely match both simulations in the resolved central region, while \citetalias{Ludlow16CM} underestimates the central densities.\protect\\
    \textit{Lower panel}: ratios of theoretical to simulated density ($\rho_{\rm theory}/\rho_{\rm sim}$), with the same colors and line styles as in the upper panel. The horizontal dotted line marks unity.\protect\\
    The vertical dashed lines mark the Power convergence radii, inside which numerical two-body relaxation can affect the profiles \citep{power03DMSofteningLength,Wu25BTZoomIn}.
    }
    \label{fig:density_profile_diemer19_vs_ludlow16}
\end{figure}

To further validate the choice of \citetalias{Diemer19concentration} over alternative concentration models (like \citetalias{Ludlow16CM}) at the individual-halo level, we compare the radial density profiles predicted by both the \citetalias{Diemer19concentration} and \citetalias{Ludlow16CM} c--M relations against direct simulation measurements.
\autoref{fig:density_profile_diemer19_vs_ludlow16} shows the most massive halos in the same $k_p=5\,h/{\rm cMpc}$, $m_s=1.8$ and $m_s=2.3$ simulations described in the main text. Across the resolved central region, \citetalias{Diemer19concentration} provides a better match to both simulations, while \citetalias{Ludlow16CM} systematically underestimates their central densities. One notable feature is that, in both BT simulations, the characteristic flattening of the density profile caused by numerical two-body relaxation begins at radii larger than the nominal Power convergence radii. Our results therefore indicate that the Power criterion, which was calibrated using standard PL simulations \citep{power03DMSofteningLength}, is too optimistic for these BT models. In contrast, \citet{Polisensky15WDMPower03Radius} found the same criterion to be overly conservative in WDM simulations. Since WDM suppresses small-scale power whereas BT enhances it, these opposite deviations suggest that the quantitative calibration of the Power criterion depends on the shape of the initial small-scale power spectrum. Differences grow again near the outer edges of the simulated profiles, where the result is sensitive to the assumed NFW profile shape rather than solely to the c--M relation; adopting an Einasto profile or a truncated NFW form can alleviate this discrepancy \citep{Einasto65EinastoProfile,Baltz07tnfw}.

These results confirm that \citetalias{Diemer19concentration} is
the more appropriate c--M model for our analysis, compared to \citetalias{Ludlow16CM}.

\end{document}